\documentclass[sigconf]{acmart}

\usepackage{enumitem}

\AtBeginDocument{%
  }

\copyrightyear{2027}
\acmYear{2027}
\setcopyright{cc}
\setcctype{by}
\acmConference[HRI '27]{Proceedings of the 2027 ACM/IEEE International Conference on Human-Robot Interaction}{March 08--12, 2027}{Santa Clara, CA, USA}
\acmBooktitle{Proceedings of the 2027 ACM/IEEE International Conference on Human-Robot Interaction (HRI '27), March 08--12, 2027, Santa Clara, CA, USA}
\acmDOI{10.1145/3833868.3874520}
\acmISBN{979-8-4007-2893-8/2027/03}

\begin{document}

\title[Breaking into Robotics]{Breaking into Robotics: Rethinking Pathways and Recursive Participation in an Open-Source Consumer Robot Ecosystem}

\author{Michael F. Xu}
\orcid{0009-0000-2632-2428}
\affiliation{%
  \institution{University of Wisconsin--Madison}
  \city{Madison}
  \country{USA}
}
\email{michaelfxu@cs.wisc.edu}

\author{Bengisu Çağıltay}
\orcid{0000-0001-7024-4957}
\affiliation{%
  \institution{Koç University}
  \city{Istanbul}
  \country{Türkiye}
}
\email{bcagiltay@ku.edu.tr}

\author{Bilge Mutlu}
\orcid{0000-0002-9456-1495}
\affiliation{%
  \institution{University of Wisconsin--Madison}
  \city{Madison}
  \country{USA}
}
\email{bilge@cs.wisc.edu}

\begin{abstract}

Entering robotics has traditionally required deep technical expertise and access to expensive physical hardware. Open-source consumer robots offer alternative pathways through shared resources, affordability, and community support. To understand how consumers begin and sustain their involvement, we conducted seven months of online community observation and 18 semi-structured interviews with Reachy Mini community members and a company community manager.
We found that newcomers worked in simulation without owning a robot, accessed hardware at community events, or asked other members to test their applications, while established members published applications and offered troubleshooting advice that helped others set up their robots. However, keeping these applications and robots functional demanded continuous effort to resolve software incompatibilities and hardware issues.
Drawing on the concept of \textit{recursive publics}, we synthesize these findings into a conceptual framework of \textit{recursive participation}: consumers draw on shared resources to enter robotics, while their development and maintenance work can sustain and expand those resources for others. From this framework, we derive five propositions that extend technology acceptance constructs to open-source robot ecosystems. Ultimately, lowering barriers to robotics requires not only open software and hardware, but also active support for the maintenance work through which participants sustain pathways for others.

\end{abstract}



\maketitle

\section{Introduction}

\begin{figure}[tb]
  \centering
  \includegraphics[width=\linewidth,alt={An illustrated four-step cycle showing one person's pathway into robotics with Reachy Mini. Step 1, explore in simulation before purchasing: the person tries the robot in a simulator on a laptop. Step 2, assemble with guidance: the person builds the robot with a printed manual and a video guide. Step 3, use and develop: the person works on a laptop next to the robot. Step 4, publish an application: the person uploads an app to share. In the center, a Company box (simulator and assembly guides) points to Steps 1 and 2, and a Community box (members sharing tips and code) points to Steps 2 and 3. An arrow from Step 4 leads to another member who adapts and shares the app, and arrows labeled recursive participation connect that member and the Community box in both directions.}]{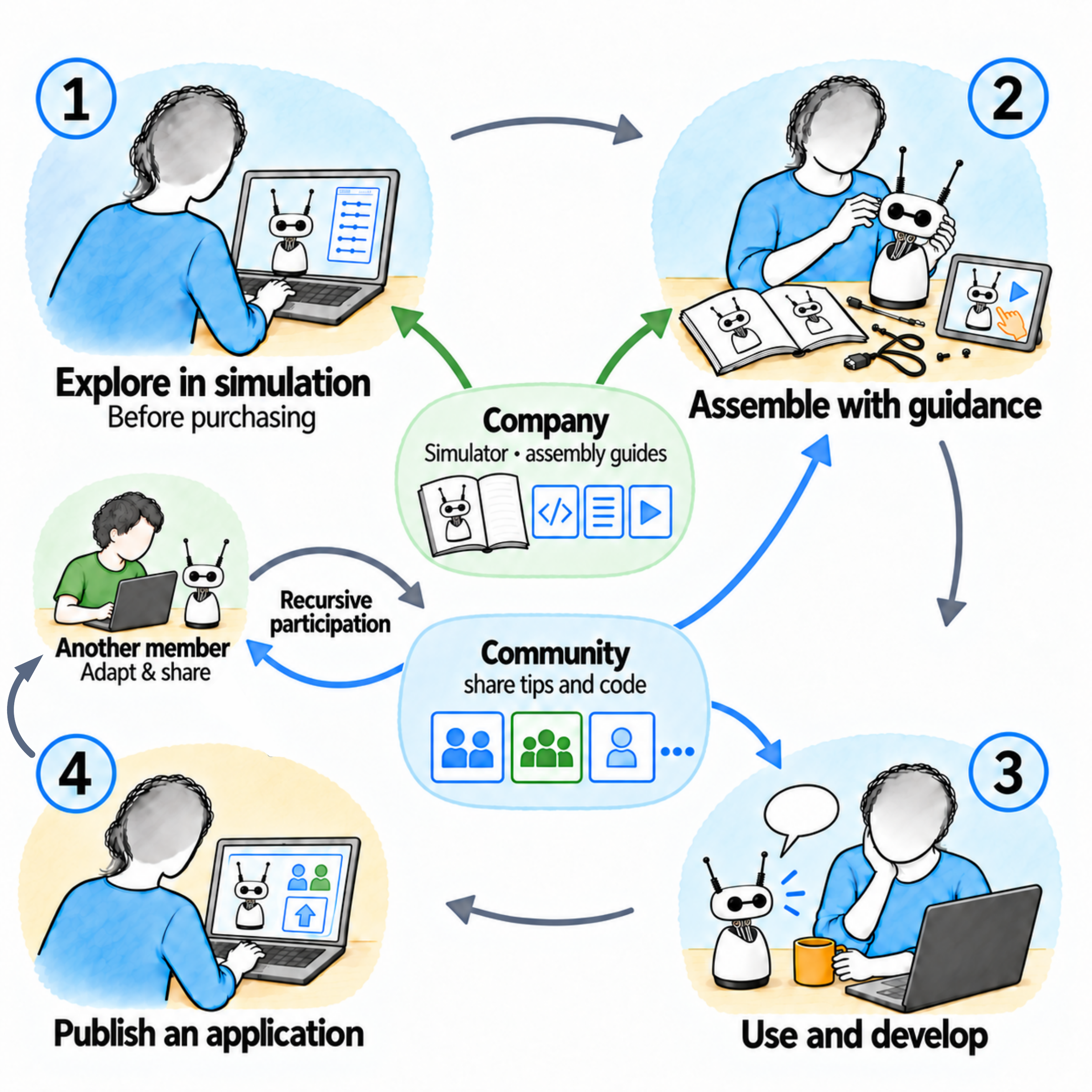}
  \caption{Pathway into robotics | Reachy Mini ecosystem: In \textit{recursive participation}, consumers draw on shared resources and contribute to expanding and sustaining them for others\protect\footnotemark.
  }
  \Description{An illustrated four-step cycle showing one person's pathway into robotics with Reachy Mini. Step 1, explore in simulation before purchasing: the person tries the robot in a simulator on a laptop. Step 2, assemble with guidance: the person builds the robot with a printed manual and a video guide. Step 3, use and develop: the person works on a laptop next to the robot. Step 4, publish an application: the person uploads an app to share. In the center, a Company box (simulator and assembly guides) points to Steps 1 and 2, and a Community box (members sharing tips and code) points to Steps 2 and 3. An arrow from Step 4 leads to another member who adapts and shares the app, and arrows labeled recursive participation connect that member and the Community box in both directions.}
  \label{fig:teaser}
\end{figure}
\footnotetext{We generated a draft of Figure~\ref{fig:teaser} with ChatGPT and then modified and refined it.}

Open-source consumer robots allow people to develop and share capabilities beyond those provided by the manufacturer. For example, Pollen Robotics' Reachy Mini~\cite{pollen_reachymini}, M5Stack's StackChan~\cite{m5stack_stackchan}, and Petoi's Bittle~\cite{petoi_bittle} combine low-cost, commercially available hardware with open-source software that people can inspect, modify, and extend. Pollen Robotics' Microduck, announced in August 2026, brings similar possibilities to a small bipedal robot, with tools for training and sharing movement policies~\cite{pollen_microduck}. These platforms offer consumers interested in robotics an entry point through both \textit{using existing capabilities} and \textit{developing new ones}.

Technology acceptance models provide a theoretical basis for understanding how people become involved with these robots. The Technology Acceptance Model~\cite{davis1989perceived}, the Unified Theory of Acceptance and Use of Technology and its consumer extension~\cite{venkatesh2003user,venkatesh2012consumer}, and the robot-specific Almere model~\cite{heerink2010assessing} explain how individual perceptions, social influences, and enabling conditions relate to intentions and use of technology. Research on open-source communities offers a complementary perspective on how users help one another and how newcomers encounter barriers to contributing~\cite{lakhani2003open,steinmacher2015systematic}, and Kelty's concept of \textit{recursive publics} describes collectives concerned with maintaining and modifying the technical, legal, and conceptual means of their own existence~\cite{kelty2008two}.

For \textit{open-source consumer robots}, understanding acceptance requires attention to an ecosystem in which the company and community members both develop and support a commercial product. People can use applications developed by others, seek help from peers, or contribute software and documentation themselves. However, unlike open-source software, which people can write, test, and share from any computer, applications for a physical robot must eventually run on functioning, compatible hardware. We therefore examine how established technology acceptance constructs can account for how a robotics company, consumers, and other stakeholders produce and maintain the conditions for \textit{entry} and \textit{continued involvement}, and how these conditions shape what subsequent users can do.

We explore how the shift toward open source is shaping participation in robotics, \textit{as consumers can both draw on and help create the resources that lower the barriers to entry and support continued involvement.} We investigate this through a case study of \textit{Reachy Mini}, an expressive desktop social robot with open-source software and a public app store. Two empirical research questions guide our investigation:
\begin{itemize}[leftmargin=1em]
\item \textbf{RQ1:} How do consumers break into robotics through an open-source consumer robot ecosystem, and how do their forms of participation change?
\item \textbf{RQ2:} How do resources, relationships, and contributions across users, the company, and the wider community enable or constrain participation in robotics?
\end{itemize}

We conducted \textit{semi-structured interviews} with $N=18$ Reachy Mini community members, including owners, application builders, non-owners, and one user who had become a company employee, offering both community and staff perspectives. We contextualized these interviews through seven months of \textit{online community observation} of Discord discussions and public LinkedIn posts, which informed recruitment and interview design. Our analysis combined deductive codes from existing technology acceptance models with inductive codes developed from participants' lived experiences.

Our findings trace how participants entered robotics and participated in the open-source community beyond purchasing and using the robot (Figure~\ref{fig:teaser}). Participants used simulation before purchasing a robot or when their hardware failed to connect. Building, configuring, and using the robot were often shared activities among household or team members. Participants also described how documentation, community assistance, and AI coding tools expanded what they could accomplish with the robot. We organize the findings around three \textit{pathways of participation in open-source robot ecosystems}: Breaking into Robotics, Contributing to the Robotics Community, and Sustaining Participation and Community Maintenance. We synthesize these findings into a conceptual framework of \textit{recursive participation}: people draw on resources provided by others, and their applications, knowledge, and support can in turn shape how others participate.
This paper contributes:
\begin{enumerate}[leftmargin=2em]
\item \textit{Recursive participation}: a conceptual framework, synthesized from our findings, that describes how people draw on shared resources and how their contributions can shape the conditions for others' participation;
\item An empirical account of the Reachy Mini ecosystem, examining how participation begins, changes, and is maintained across users, community members, and company staff;
\item A research agenda of five propositions that extend technology acceptance constructs to open-source consumer robot ecosystems, distinguishing what is specific to robots from what they share with open-source software and hardware.
\end{enumerate}

\section{Related Work}
We review research on technology acceptance, open-source participation and maintenance, and robot ecosystems, then combine these strands into four components of our framework.

\subsection{Technology Acceptance and Continued Robot Use}
The Technology Acceptance Model (TAM) emphasizes perceived usefulness and ease of use~\cite{davis1989perceived}. The Unified Theory of Acceptance and Use of Technology (UTAUT) brings together performance expectancy, effort expectancy, social influence, and facilitating conditions to explain technology use in organizational settings~\cite{venkatesh2003user}, and its consumer extension adds hedonic motivation, price value, and habit~\cite{venkatesh2012consumer}. In HRI, the Almere model incorporates perceived sociability, social presence, and trust~\cite{heerink2010assessing}, and \citet{de2013exploring} examined factors influencing social robot acceptance, which we adopted as the starting point for our deductive coding.

Robot acceptance research also considers how involvement develops over time. \citet{de2018phased} proposed a phased framework of changing expectations and the integration of robot use into everyday life, and work on mobile telepresence robots describes movement between acceptance phases, including periods of non-use~\cite{baggett2024temporal, baggett2025fluidity}. Critiques of TAM, however, question whether repeated extensions sufficiently advance explanations of adoption~\cite{benbasat2007quo} and call for greater attention to contextual and social processes~\cite{bagozzi2007legacy}. Building on these concerns, we examine a feedback relationship in which participation can change the resources and support available to \textit{subsequent} users.

\subsection{Participation and Maintenance in Open-Source Ecosystems}
Research on \textit{appropriation} examines how people adapt technologies and incorporate them into their practices~\cite{dourish2003appropriation,dix2007designing, tchounikine2017designing}. Work on end-user software engineering studies how people create software to pursue their own goals~\cite{ko2011state} and how users with different levels of expertise cooperate through shared customizations and local technical support~\cite{gantt1992gardeners}, while end-user robot programming research considers tools that enable people with varying levels of programming expertise to create robot behaviors~\cite{ajaykumar2021survey, porfirio2018authoring, huang2017code3, karli2024alchemist}. Open-source community research describes the collective arrangements supporting such activities, including fluid roles, user-to-user support, and the factors that shape participation and engagement~\cite{lakhani2003open, crowston2008free, kaur2022understanding}. Kelty's \textit{recursive publics}~\cite{kelty2008two} maintain the means of their own collaboration. \citet{fischer2011understanding} similarly describes \textit{cultures of participation}, in which people move between consuming and contributing, and the systems they use evolve through their contributions. In company-sponsored communities, however, the sponsor typically retains control over who can shape the project's direction~\cite{west2008role}.

Although open-source initiatives create opportunities for the community, maintaining them requires continuing labor~\cite{coelho2017modern}. \citet{jullien2019preliminary} propose a preliminary micro-economic theory of how open-source projects attract and lose contributor resources across a lifecycle of initiation, growth, maturity, and decline.  \citet{eghbal2020working} examines the demands placed on people maintaining widely used open-source software, such as managing bug reports and feature requests. %
We examine how participation pathways and the sustenance labor take shape in an open-source consumer robot community.

\subsection{Robot Ecosystems and Organizational Interdependence}
\citet{vsabanovic2010robots}'s framework of mutual shaping describes how robots and social practices develop in relation to one another. Owners' customization of robot accessories, for example, draws on community knowledge and offerings from companies and independent vendors~\cite{joshi2025social}. In open-source robotics, applications built on the Robot Operating System (ROS) depend on packages maintained by specialized working groups~\cite{kolak2020takes}, and inadequate documentation, absent maintainers, and limited time hinder package reuse and contribution~\cite{estefo2019robot}. However, open-source robotics is still limited by hardware dependencies that require access to physical components~\cite{mellis2012collaboration}, but may still invite people to build and customize their own (\textit{e.g.},  handcrafted open-source robots such as Blossom~\cite{suguitan2019blossom}).

Continued use of a device also depends on functioning hardware and the people and services that maintain and repair it~\cite{rosner2014designing}. Relationships among owners, repair services, and material resources sustained Sony's AIBO robotic dogs after official support ended~\cite{fleres2025aibo}, and in HRI, \citet{kamino2026kept} show that Moxie's transition to community-supported open-source operation redistributed work and changed who could participate. \citet{matheus2026we} propose \textit{deployable research products}, sustained within the research community, to reduce HRI's reliance on commercial platforms.

Building on these studies, we examine how labor for maintaining shared resources supports entry into robotics with subsequent participation during active platform development (Table~\ref{tab:positioning}).

\begin{table*}[t]
\caption{Five perspectives on participation. In the Reachy Mini community, access to hardware and ongoing support shape who can test, share, and maintain robot applications.}
\label{tab:positioning}
\small
\setlength{\tabcolsep}{4pt}
\newcommand{\PosCell}[1]{\begingroup\raggedright #1\par\endgroup}
\begin{tabular}{@{}p{0.37\textwidth}p{0.27\textwidth}p{\dimexpr0.36\textwidth-16pt\relax}@{}}
\toprule
\PosCell{Research area} & \PosCell{Focus of prior work} & \PosCell{What this study adds} \\
\midrule
\PosCell{Technology acceptance~\cite{davis1989perceived, venkatesh2003user, heerink2010assessing, de2013exploring}} & \PosCell{Adopter beliefs and support} & \PosCell{How participants create support for others} \\
\PosCell{Open-source software communities~\cite{lakhani2003open, crowston2008free, kaur2022understanding, west2008role}} & \PosCell{Peer support and fluid roles} & \PosCell{Participation that also depends on hardware} \\
\PosCell{Recursive publics~\cite{kelty2008two}; cultures of participation~\cite{fischer2011understanding}} & \PosCell{Collective upkeep and co-evolution} & \PosCell{Upkeep tied to others' ease of use and entry} \\
\PosCell{End-user programming and DIY robots~\cite{ko2011state, ajaykumar2021survey, gantt1992gardeners, suguitan2019blossom}} & \PosCell{Creating and sharing applications} & \PosCell{App circulation and upkeep among consumers} \\
\PosCell{Open-source hardware and robot upkeep~\cite{mellis2012collaboration, fleres2025aibo, kamino2026kept, rosner2014designing}} & \PosCell{Parts access; upkeep once support ends} & \PosCell{Testing and repair during active support} \\
\bottomrule
\end{tabular}
\end{table*}

\subsection{Components of Recursive Participation}
\label{sec:components}
The work reviewed above on technology acceptance, open-source communities, and robot upkeep yields four components of the framework we develop in Section~\ref{sec:model}. \textit{Community Resources} are the software, documentation, and peer support that the company and users provide, which acceptance models often treat as facilitating conditions~\cite{venkatesh2003user, heerink2010assessing}. \textit{Participation} includes fluid and layered roles~\cite{crowston2008free, fischer2011understanding}. The \textit{Contribution and Upkeep} component describes how participants add to and maintain shared resources~\cite{kelty2008two, kolak2020takes}. \textit{Company Stewardship} captures how the company's development, support, and repair decisions shape what the community can sustain~\cite{fleres2025aibo, kamino2026kept}. We relate these components to our themes (Section~\ref{sec:analysis}) and propositions (Section~\ref{sec:pathways}).

\section{Case Study: The Reachy Mini Ecosystem}
Reachy Mini is an expressive desktop social robot from Pollen Robotics, which joined Hugging Face in April 2025 and opened orders for the robot in July 2025~\cite{reachymini_launch}. Sold as an assembly kit, it combines a movable head, body, and antennae with a camera, microphones, and a speaker. Its open-source software supports programming robot behaviors, a simulator allows people to develop and test code without owning hardware, and a public app store hosted on Hugging Face supports publishing and downloading applications~\cite{reachymini_apps}. Documentation, code repositories, and Discord discussions among community members and company staff support development and troubleshooting.
Community beta testing took place during autumn 2025, followed by a reported shipment of 3,000 robots in mid-December~\cite{passanisi_reachyrollout}. Our observation and interviews (December 2025 to August 2026) thus cover the platform's early rollout, as people were finding pathways into robotics and helping develop the resources supporting their continued involvement.

\section{Methods}
\label{sec:methods}

We combined seven months of online community observation with 18 semi-structured interviews, which we analyzed thematically.

\subsection{Data Sources}
\label{sec:data-sources}
This study was approved by the University of Wisconsin--Madison Institutional Review Board. All interview participants provided informed consent. The approved protocol also covered our passive observation of public Discord channels open to anyone and of LinkedIn posts visible without logging in (Section~\ref{sec:observation}). We discussed our study goals with company staff. We report field observations only in paraphrase, without usernames, direct quotes, images, or details that could identify a post or its author.

\subsubsection{Online Community Observation.}
\label{sec:observation}
We observed public discussions about Reachy Mini on Discord and LinkedIn from December 2025 through June 2026. The Discord server's Reachy Mini section had public channels for getting started, general discussion, sharing applications, and support. The company also ran private channels for beta testers and for small groups of customers (``pods''). Our observations covered only public posts. Over these seven months, the first author visited the platforms about every three days, reviewed new messages and posts, and recorded field notes. We discussed the notes with the research team and used them in two ways. First, they shaped recruitment and the interview guide: observing community members build in the simulator before owning a robot led us to recruit non-owners, and discussions around the company's instruction for AI coding agents led us to ask about AI-assisted development. Second, they provide illustrative examples in our findings, which we mark as field observations. We used the notes for context, and developed themes from interview data alone.

\textit{Reflexivity.} The first author participated in Reachy Mini's beta program and was part of the community. This familiarity helped him follow participants' references to particular resources and events during interviews and informed how we read the transcripts. Because it could also lead us to take the community's assumptions for granted, the co-authors, who were not community members, reviewed and discussed the observational notes, codes, and themes.

\subsubsection{Participants and Recruitment.}
We interviewed 18 participants: 17 community members and one member who later became the company's community manager. Two participants were recruited through Discord and 16 through LinkedIn. A pre-interview screening survey assessed eligibility and collected background information on participants' involvement. Eligible participants were at least 18 years old, could communicate in English, and were members of the Reachy Mini community. %
Participants lived in 10 countries. Thirteen participants, including the community manager, owned robots. One awaited delivery, two worked without their own hardware, and two accessed robots through organizations. Participants ranged in age from 22 to 54. Eleven reported their gender as male, six as female, and one as non-binary/third gender. Table~\ref{tab:participant-overview} summarizes participant demographics. %

\begin{table*}[t]
\begingroup
\centering
\definecolor{participantborder}{HTML}{B5C1CB}
\definecolor{participantaccent}{HTML}{254B66}
\definecolor{participantmuted}{HTML}{435260}
\definecolor{participantowner}{HTML}{EBF4E9}
\definecolor{participantwaiting}{HTML}{FFF4D6}
\definecolor{participantorganization}{HTML}{E8F0FA}
\definecolor{participantnonowner}{HTML}{F0F1F3}
\newcommand{\ParticipantCard}[6][participantowner]{%
\begin{minipage}[t]{\dimexpr(\linewidth-15pt)/6\relax}%
\setlength{\fboxsep}{1.1mm}%
\setlength{\fboxrule}{0.35pt}%
\fcolorbox{participantborder}{#1}{%
\begin{minipage}[t][\dimexpr22mm-2\fboxsep-2\fboxrule\relax][t]%
{\dimexpr\linewidth-2\fboxsep-2\fboxrule\relax}%
\sffamily\fontsize{8}{9.1}\selectfont\raggedright
{\fontsize{9.5}{10.5}\selectfont\bfseries #2}\hfill
{\fontsize{7.5}{9}\selectfont #3}\par
{\color{participantmuted}#4}\par
{\color{participantaccent}\bfseries #5}\par\vspace{2pt}
#6
\end{minipage}}%
\end{minipage}%
}
\ParticipantCard{P2}{45--49, M}{Netherlands}{Owner / staff}{Robotics hobbyist turned community manager}%
\hfill%
\ParticipantCard[participantwaiting]{P4}{25--29, M}{US}{Awaiting delivery}{Researcher; tested apps in simulation}%
\hfill%
\ParticipantCard{P5}{45--49, F}{US}{Owner}{Python learner; published an app template}%
\hfill%
\ParticipantCard[participantorganization]{P6}{20--24, NB}{US}{Employer-owned}{CS graduate; explored AI lessons for children}%
\hfill%
\ParticipantCard{P7}{50--54, M}{Poland}{Owner}{Former programmer; built robot personas with child}%
\hfill%
\ParticipantCard[participantnonowner]{P8}{25--29, F}{Turkey}{Non-owner}{AI graduate; published apps and contributed code}%
\par\vspace{3pt}\noindent%
\ParticipantCard{P10}{40--44, M}{Spain}{Owner}{Industrial engineer; published and maintained an app}%
\hfill%
\ParticipantCard{P11}{35--39, F}{UK}{Owner}{Neuroscientist; built a hackathon prototype}%
\hfill%
\ParticipantCard[participantorganization]{P12}{35--39, F}{New Zealand}{Nonprofit-owned}{Former developer; robot upkeep and public demos}%
\hfill%
\ParticipantCard[participantnonowner]{P14}{20--24, M}{India}{Non-owner}{CS student; built a health-monitoring app in simulation}%
\hfill%
\ParticipantCard{P16}{40--44, M}{Saudi Arabia}{Owner}{Software engineer; assembled robot with children}%
\hfill%
\ParticipantCard{P18}{45--49, M}{US}{Owner}{Cloud technologist; peer support; sold accessories}%
\par\vspace{3pt}\noindent%
\ParticipantCard{P19}{25--29, M}{US}{Owner}{Software engineer; robot connection issues}%
\hfill%
\ParticipantCard{P20}{30--34, M}{US}{Owner}{Neuroimaging engineer; robot turns toward sound}%
\hfill%
\ParticipantCard{P21}{40--44, F}{Scotland}{Owner}{Software engineer; beta-tested and published apps}%
\hfill%
\ParticipantCard{P24}{25--29, M}{UAE}{Owner}{IoT practitioner; built conversations between robots}%
\hfill%
\ParticipantCard{P26}{35--39, M}{Spain}{Owner}{Cloud architect; shared code before robot delivery}%
\hfill%
\ParticipantCard{P27}{40--44, F}{US}{Owner}{Product professional; robot games with children}%
\par\vspace{3pt}

\caption{Hardware access varied among the 18 participants. Thirteen owned robots (green), one awaited delivery (yellow), two used an organization's robot (blue), and two were non-owners (gray).}
\label{tab:participant-overview}
\endgroup
\vspace{-12pt}
\end{table*}

\subsubsection{Semi-Structured Interviews.}
We conducted the interviews over Zoom in July and August 2026. We explored how participants first encountered Reachy Mini, what they hoped to do, and their subsequent experiences using, configuring, or building with it, including specific episodes such as their initial setup and particularly rewarding or frustrating experiences. Follow-up prompts covered configuration, application development and publication, AI coding tools, reduced or discontinued involvement, supporting resources and relationships, the benefits and challenges of openness, and expectations of the company and community. The full interview guide and observation protocol are provided in the supplementary materials. Excluding consent and closing procedures, interviews lasted 35--67 minutes ($M=49$ minutes). With participants' consent, we recorded the interviews and used Zoom's automatically generated transcripts. Participation was voluntary and uncompensated.

\subsection{Analytical Approach}
\label{sec:analysis}

We used a hybrid deductive--inductive thematic approach~\cite{fereday2006demonstrating}. Our initial coding template was adapted from the literature review of social robot acceptance variables in \citet{de2013exploring}, which organizes them into utilitarian and hedonic attitudinal beliefs, social normative beliefs, control beliefs, and user characteristics. We also coded for attitudes toward use, use intention, and actual use, the latter referring to participants' reports of their activities and use patterns. Alongside these deductive codes, we developed inductive codes for the specific resources, relationships, and forms of labor enabling participation in the ecosystem. The first author conducted all interviews, reviewed the transcripts, and led the primary coding and theme development. The team periodically discussed codes, interpretations, and candidate themes. Code definitions were refined throughout the analysis.

We organized inductive codes into four cross-cutting themes: \textbf{T1}, \textit{Entry is scaffolded by the open-source ecosystem}; \textbf{T2}, \textit{Participation is layered, intermittent, and distributed}; \textbf{T3}, \textit{Contributions and upkeep reshape the conditions for participation}; and \textbf{T4}, \textit{Openness distributes responsibilities for maintenance and governance}. In order, T1 to T4 develop the four components from Section~\ref{sec:components}: community resources, participation, contribution and upkeep, and company stewardship. We present these themes under three pathways, \textit{Breaking into Robotics}, \textit{Contributing to the Robotics Community}, and \textit{Sustaining Participation and Community Maintenance}, which overlap rather than follow in sequence: people could begin before owning a robot, combine different forms of participation, or pause and return. The deductive codes inform what participants valued, how they assessed their ability and effort, and what they contributed, while the inductive codes connect these reflections to the surrounding resources, relationships, and labor.

For 15 of the 20 deductive codes, we identified examples in 10 to 18 interviews. The remaining five were companionship (eight), anthropomorphism (seven), realism (five), intelligence (three), and anxiety toward robots (zero). The less common codes mostly concern the robot as a social agent, which may reflect participants' interest in Reachy Mini as a platform to build on rather than as a companion. Because the deductive codes mainly confirmed that established acceptance constructs were present, the Findings focus on the inductive themes, which show how the ecosystem shaped these constructs. Per-code counts and the code--theme mapping are provided in the supplementary materials.

\section{Findings}
\label{sec:findings}
Within three pathways, we examine participants' motivations and how resources and relationships across participants, the company, and the wider community supported or constrained involvement.

\subsection{Breaking into Robotics}
Participants' interests initially drew them toward robotics, but their expertise, access to hardware, and ability to effectively obtain help shaped how they could begin (T1).

\subsubsection{Motivations for Entering Robotics}
Participants approached Reachy Mini with different ideas about what they wanted to do and whom their involvement would benefit. P5 wanted help in the kitchen, such as storing recipes and being guided through cooking, and for P11, the appeal was being able to ``\textit{program something on the computer and see a behavior in a robot.}'' P21 was ``\textit{trying to solve problems for myself, really},'' building ``\textit{an assistant that would help me log when I was having migraines, what medications I was taking.}'' P10, who had experimented with Raspberry Pi and Arduino, wanted to explore social robotics in his free time; P14 used the simulator for a university project on patient monitoring; and P18 wanted to explore commercial uses of the robot, such as an office receptionist.

Some participants instead sought to create opportunities for others. P6 explored Reachy Mini through an employer that planned to use it in a children's enrichment program, and P12 introduced it to a nonprofit providing community access to AI technologies, assembling the organization's robot at a public library so visitors could watch and ask questions. At home, P16 involved his children in assembling the robot and testing existing applications to teach them how to interact safely with robots. P27 saw familiarity with robots as preparation for her children's future: ``\textit{My kids are growing up in this world where robots are going to be more important [...] if we can get them to a place where they're natively engaging with robots, it will make their lives easier in the future, potentially.}''

\subsubsection{Finding a Workable Way to Begin}
The company's simulator allowed participants to explore whether their ideas were feasible \textit{before} committing to hardware. P5 tested conversations in the simulator, which made her more confident about purchasing the robot: ``\textit{if I couldn't weed it out on the simulator, why would I have bought the robot right off?}'' For P8, simulation supported involvement without ownership: ``\textit{I never owned one (Reachy Mini). I just worked on the simulation, like I said, to learn (robotics).}'' She accessed physical hardware through a hackathon that supplied robots. For P19, whose assembled robot was not connecting properly to his computer, testing code quickly in simulation let him keep developing: ``\textit{the barrier to robotics was suddenly, like, zero.}'' In our field observations, members awaiting their robots also discussed simulator projects, one describing dozens completed before the robot arrived.

Company-provided guides also eased onboarding. P11 contrasted Reachy Mini's assembly with an unfinished Raspberry Pi project, where sourcing and combining components had become difficult: ``\textit{I got lost in the process, and I never got around to actually build up something.}'' Reachy Mini instead arrived as a kit, and P5 combined the supplied assembly booklet and video with additional videos to clarify unfamiliar steps. Printed cable lengths in the booklet also helped her identify which cord to use: ``\textit{If I measure it, it's right, it's the same, it's fine.}''

AI coding resources provided by the company also let users get straight into programming. P21, a software developer without robotics expertise, used AI coding tools with these resources to publish applications on the app store: ``\textit{I don't know anything about robotics, but I was able to explain in natural language what I wanted}.'' P18, an experienced software engineer, found that the platform's software abstraction let him apply his existing coding skills to a physical robot, which gave him confidence to pursue robotics projects: ``\textit{I don't have to go get a PhD in robotics.}''

However, this ease depended partly on prior experience, as P21 recognized: ``\textit{what seems easy to me, I can see, is not always easy to other people, and I think I forget my background sometimes}.'' P27, a product manager, struggled to build an application in simulation and set the effort aside without seeking help; she wanted assistance that bridged different backgrounds: ``\textit{I needed a product person to say, `oh, I understand why you don't understand.'}'' In our field observations, when a member without programming experience said that modifying an application required skills they lacked, others, including a staff member, pointed them to AI coding agents and the company's instruction files. The ecosystem thus offered multiple ways to get started, but participants' prior experience and access to hardware shaped which activities they could pursue.

\subsection{Contributing to the Robotics Community}

Users took different, yet often overlapping, roles in contributing to the open-source robotics community, such as testing existing applications, contributing software, or sharing advice (T2, T3).

\subsubsection{Evolving Forms of Participation}
Participants moved fluidly between building, configuring, and regularly using applications. One user joined the beta program, purchased the robot, and contributed as a builder before taking on a community-manager role after visiting the company. P20 had tried applications made by others but described himself as ``\textit{a builder with the longer hope of becoming a user},'' developing a software system he hoped to access through Reachy Mini as an everyday physical interface. Working with the robot also changed what he imagined being able to do: ``\textit{I think I see more possibilities of what I could do with a robot. Like, I think in the past, it just seemed so out of reach.}'' For P5, building and everyday use already coexisted: alongside developing and sharing applications, ``\textit{I turn her (Reachy Mini) on every day, and I talk to it every day while I'm making my coffee.}'' Interest in development could also persist through interruptions: P21 paused development while moving house but planned to revisit her projects and explore what recent software updates would make possible.

Configuration could also be shared within a household. P7's daughter suggested personalities and backstories for the official Conversation App, while P7 used ChatGPT and Gemini to generate prompts and saved them into the application's configuration: ``\textit{She was the contributor, I was the executor.}''

\subsubsection{Making Work Available to Others}
Participants often extended resources shared by other community members and gave back by sharing new applications. P5 tested existing applications to learn what she liked and disliked about robotics before building her own, then published a foundation with two configurable personas that others could adapt: ``\textit{I shared it because I feel like people sharing is what kind of has gotten me going}.''

Help also circulated through participants. After obtaining company assistance through Discord to install an application, P7 relayed the guidance to another member with a similar difficulty: ``\textit{someone had similar problems to mine, so I wrote, `oh, they (the company) recommended me to do this and that.'}'' P12, who found documentation difficult to locate, relied on community members who would ``\textit{redirect me to the right documentation}.'' P7 nevertheless expected the company to provide reusable ``\textit{building blocks, APIs, templates.}'' He explained, ``\textit{[This] is something that Pollen Robotics has to do. They have the skills, they know the device [...] and they've got their roadmap for the product development.}''

Contributions also fed back into shared resources. P8, who did not own a physical robot, identified small bugs and missing functionality in the simulator and submitted proposed fixes to the project's repositories, so her own development needs produced resources that others could use. After publishing an application she developed in simulation, she asked in Discord for someone to test it on physical hardware; a community member reported that it worked and suggested an improvement to its tracking feature. Similarly, during beta testing, P18 requested that exact cable lengths be printed in the assembly manual and later saw the company incorporate them, the same printed lengths P5 relied on during assembly.

The company also shaped the resources available to participants. According to P2, the development team was prioritizing conversational capabilities, vision features, and onboarding support to lower barriers for less technical newcomers and meet users' expectations. In our field observations, a staff member announced in January 2026 that the official Conversation App could serve as a template for new applications, noting that many members had already been copying and modifying it by hand.

\subsection{Sustaining Participation and Maintenance}

Maintaining the open-source community involved ongoing technical work, judgments about trust, and decisions about how much effort and support people could continue providing (T3, T4).

\subsubsection{The Burden of Maintenance}
Keeping existing applications usable often required continued labor from community members. P8 repaired an application after an SDK update introduced an incompatibility, although she characterized the fix as simple. For P12, updates could require restoring the robot's configured behavior: ``\textit{we would have some issues and have to reinstall the app, and then put the personality back in there},'' which she did from a separate document. Configuring the robot was therefore labor that could recur as the underlying software changed.

Serviceability is necessary for sustained participation. After experiencing hardware problems, P27 questioned whether the company's policy of directing users to Discord was an adequate route to assistance: ``\textit{where am I supposed to go with a broken unit?}'' From the staff side, P2 described remotely diagnosing faults with two customers, including ``\textit{estimating how skillful they are}'' and whether they were willing to obtain testing equipment, and offering replacement parts to those unwilling to undertake that work.

\subsubsection{Need for Safeguarding}
Sustaining participation also involved deciding which applications to install and what safeguards to rely on. P7's robot configuration once failed around the time he installed a community app, and although the timing might have been coincidental, the experience discouraged further experimentation: ``\textit{I stick to the official ones (apps).}'' He wanted clearer communication from the company about whether community apps could affect the robot's existing capabilities and configurations. To assess the quality and security of applications from the app store, P26 asked AI coding agents to explain their connections and check for potential vulnerabilities: ``\textit{I don't want my Reachy to wake up in the night and start taking screenshots.}'' Concerned about what his children might disclose to third-party models, P16 limited their interaction with the robot and planned to run a language model locally.
For the company, P2 suggested automated tests and AI code review as possible safeguards, while cautioning against procedures that would delay publication or make contributing more difficult.

\subsubsection{Sustaining Participation}

Participants' expectations of the company shaped whether they would continue being involved. P18 had invested substantial time in some projects but remained cautious about committing more while the platform was still developing, and wanted the company to communicate its intentions by ``\textit{setting a direction and providing kind of a North Star.}'' P27 saw company stewardship as central to sustaining participation: drawing on her experience running a nonprofit, she described her own role as being to ``\textit{provide the container}'' and saw Hugging Face as playing a similar role by providing resources, helping people get started, and directing them toward others who could help.

The burden of maintaining published applications could also hinder further contribution. P21 explained, ``\textit{when you're having fun prototyping things, you forget about the whole production aspect of putting something in the wild like that.}'' Such demands also informed the company's priorities. P2 described removing a web interface to reduce the code requiring upkeep and encouraging a community member to take on that functionality, and emphasized pacing development given the risk of burnout in community projects: ``\textit{Even if it's free and free to use for people, it's still a job to maintain stuff.}''

Whether community members take on this labor may shape the platform's longevity. If company support ended, P10 anticipated that community-driven development could continue, perhaps more slowly and with fewer newcomers, because ``\textit{the code is there and the community is there.}'' P2 was less confident that the community was yet established enough to maintain the ecosystem independently.

\section{Discussion}

We synthesize our findings into the conceptual framework of recursive participation and discuss how it extends technology acceptance models. We derive propositions for research on expanding pathways into open-source consumer robotics ecosystems.

\subsection{A Conceptual Synthesis}
\label{sec:model}
Across participants' backgrounds, the conditions for breaking into robotics were shaped by the labor and contributions of earlier participants. A solution to one person's problem guided another community member, and efforts for maintaining the robot ecosystem helped with its continuity and sustainability as it continued to grow and evolve.%
We draw on~\citet{kelty2008two}'s concept of recursive publics to describe this relationship as \textit{recursive participation}: people participate through resources that their own labor can help modify and maintain, which can support their own continued involvement or make a participation pathway possible for someone else.

\subsubsection{Extending Technology Acceptance Models}
Our framework extends the existing technology acceptance frameworks and considers the company-provided resources, community support, and individual user beliefs as factors of technology acceptance. Although UTAUT~\cite{venkatesh2003user} and Almere~\cite{heerink2010assessing} account for external support mechanisms, it is often framed as pre-existing environmental factors. In contrast, our findings suggest that these facilitating conditions are \textit{dynamic outputs} generated in part by users themselves. In open-source robot ecosystems, when community members publish applications or offer troubleshooting advice, they create and maintain the infrastructure that enables others to participate.
Most participants brought technical experience to their early involvement in the community, which aligns with existing theoretical concepts such as personal innovativeness and computer self-efficacy~\cite{agarwal1998conceptual, venkatesh2000determinants}. Recursive participation, however, suggests that participants willingly put labor to make their expertise available to others through shared code, improved instructions, and troubleshooting.

\subsubsection{The Recursive Participation Framework}
\begin{figure}[t]
    \centering
    \includegraphics[width=\linewidth,alt={A diagram of the recursive participation framework with five boxes. An arrow labeled lowers barriers to entry runs from Community Resources (for example, SDK and simulation software, instructions for users and coding agents, and layered support) to Participation (distributed participation with fluid roles and layered participation pathways). Participation leads up to Contributions (for example, publishing applications and sharing tips) and down to Maintenance (for example, compatibility fixes and component repair), and both lead back to Community Resources, closing two loops. At the bottom, Company Stewardship connects through dashed arrows to Community Resources (provides and updates), Maintenance (maintenance decisions), and Participation (direction and feedback, in both directions).}]{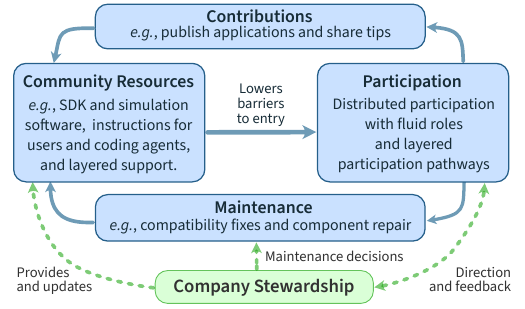}
    \caption{Community resources support entry into robotics. Participants expand these resources through contributions and keep them usable through maintenance. These two loops represent Contribution and Upkeep. Dashed arrows show how the company provides resources, makes maintenance decisions, and exchanges feedback with participants.
    }
    \Description{A diagram of the recursive participation framework with five boxes. An arrow labeled lowers barriers to entry runs from Community Resources (for example, SDK and simulation software, instructions for users and coding agents, and layered support) to Participation (distributed participation with fluid roles and layered participation pathways). Participation leads up to Contributions (for example, publishing applications and sharing tips) and down to Maintenance (for example, compatibility fixes and component repair), and both lead back to Community Resources, closing two loops. At the bottom, Company Stewardship connects through dashed arrows to Community Resources (provides and updates), Maintenance (maintenance decisions), and Participation (direction and feedback, in both directions).}
    \label{fig:recursive-participation}
    \vspace{-12pt}
\end{figure}

We propose the Recursive Participation Framework (Figure~\ref{fig:recursive-participation}), shifting the lens from individual consumer adoption to more holistic, ecosystem-level sustenance of robotics. The framework introduces three core tenets: \textbf{Users as Infrastructure:} Participants are not just users of the robot. Their labor for troubleshooting, sharing code, and shared experiences become scaffolding that enables future adopters to participate in the robotics ecosystem. \textbf{Layered Agency:} Interaction with the robotic ecosystem is decoupled from ownership and singular expertise. The robot's utility is distributed across collaborative roles. \textbf{The Maintenance Mandate:} Sustained participation is threatened by the burden of software incompatibilities and hardware faults. Community members need to contribute to the maintenance and upkeep of the ecosystem.

Our framework follows \citet{vsabanovic2010robots}'s concept of mutual shaping, as user engagement continuously alters the ecosystem's underlying resources. For example, P18's suggestion to add cable lengths to the assembly manual was realized by an official documentation update by the company stewardship, which P5 later relied on to build her robot, demonstrating how the \textit{feedback loop} forms (Figure~\ref{fig:recursive-participation}) through which participant labor shapes future onboarding.

P8's path is an exemplary representation of the full recursive participation loop. Without owning a robot, she developed an application in the company's simulator (community resources) and obtained hardware testing from another member ( participation), then submitted fixes for simulator bugs (contributions) and repaired her application after an SDK update (\textit{i.e.}, maintenance), helping improve and maintain the resources she had relied on to get started. We therefore argue that in open-source robotics communities, participation is a recursive process continuously reshaping the technology and its community. Rather than proposing a new technology acceptance model, Section~\ref{sec:pathways} specifies how recursive participation extends established acceptance constructs.

\subsection{Research Propositions}
\label{sec:pathways}

To clarify how this open-source robotics community differs from other open-source initiatives, we compare our findings across three layers. First, some dynamics are shared with open-source software communities~\cite{crowston2008free, kaur2022understanding}, such as shifting roles (P5, P7, P8), relayed advice (P7), and upkeep through updates (P8, P12). Second, some dynamics are shared with open-source hardware communities~\cite{mellis2012collaboration, rosner2014designing}, such as, testing requires working hardware (P19) and a broken unit requires accessing parts and diagnosis (P2, P27). Third, specific dynamics for open-source consumer robots appear where software and hardware are tightly coupled and shared code becomes embodied behavior in people's homes. In Reachy Mini community, simulation enabled participants to start building without a robot (P5, P14, P19) but did not replace the physical robot (P8). Because the robot is a consumer product, owners need not be programmers, and household members also shaped and tested its behavior (P7, P16). We observed that community applications transformed the robot and its use from a developer's platform to an in-home companion, so owners weighed its compatibility (P7), security (P26), and children's use (P16) before installing them.
We suggest five propositions for future HRI research on open-source robot ecosystems. Each proposition extends one established acceptance construct from the \textit{individual adopter} to the \textit{robot's ecosystem}.

\textbf{Proposition 1: Fluid and Distributed Roles.} \textit{Actual use} is not limited to one adopter's use of the robot. Participation roles can shift within a person and be distributed across owners, non-owners, and households. P5 experimented in simulation before purchasing a robot and later combined development with daily use, P8 published an application without owning a robot, and household members helped configure and test applications (P7, P16). Building on research on acceptance over time~\cite{de2018phased}, our framework treats actual use as participation across these roles.

\textbf{Proposition 2: Ecosystem-Driven Ease of Use.} \textit{Perceived ease of use} can reflect labor performed by other community members. P12 relied on peers to locate documentation, while P8 obtained hardware testing through another owner. Our framework emphasizes \textit{ecosystem-driven ease of use}: what participants find manageable depends partly on the community resources and assistance they can draw on, so studying perceived ease of use may require examining how participants perceive and obtain that support.

\textbf{Proposition 3: The Maintenance Burden.} \textit{Use intention} can include the intention to keep maintaining applications a contributor has shared. Keeping contributions usable requires support beyond publishing. P8 repaired an application after an SDK update, while P21's intention to publish more depended on the upkeep she expected. Similarly, in the ROS community, dependencies on foundational working groups grew faster than those groups' membership and package contributions~\cite{kolak2020takes}. On a robot, confirming that a repaired application still works may require re-testing on hardware, which non-owners such as P8 must arrange through others. Our framework connects this maintenance work with breaking into robotics: resources available to newcomers depend partly on whether earlier contributors can continue to maintain them.

\textbf{Proposition 4: Company Stewardship.} \textit{Facilitating conditions} change with company decisions, which shape what the community can sustain. P2, the community manager, described removing a web interface to reduce the code requiring upkeep and encouraging a community member to take on that functionality, while robot repair stayed largely with the company (P2, P27). P18 also wanted the company to signal where the platform was heading, so that later changes would not blindside contributors who had already invested time. Whereas other cases such as Moxie~\cite{kamino2026kept} and AIBO~\cite{fleres2025aibo} examine how others sustained robots after support ended, our findings highlight the company's role during \textit{active} development, when company plans guide community contributions and its maintenance and repair decisions shape what members may need to sustain.

\textbf{Proposition 5: Safeguards for Community Applications.} \textit{Trust} extends from the robot to the applications others share: recursive participation depends on whether owners keep installing those applications. Company-initiated safeguards could address the compatibility and security concerns that made owners cautious about downloading community-published content (P7, P26) but could also discourage contributors if company review delays publication (P2). Future research could examine how app review may take this balances into consideration.

\subsection{Limitations}

Our account of recursive participation is limited by frictions and counter-cases in our data as well as the scope of our study.

Not every pathway in our data revealed sustained or recursive participation. Of the 18 participants, eight described pauses in use, seven described blocked or absent hardware, and three deliberately limited their use. Available resources did not necessarily ensure help-seeking or trust (P7, P27). Our field observations point to frictions that the interviews may underrepresent. During delivery delays in spring 2026, members questioned the company's communication, and one said they would pause participation in discussions until receiving a shipping notice. Another reported listing a newly delivered robot for resale, unopened, after objections from someone in their household.

Our conceptual synthesis is grounded in one robotics ecosystem case study and rests primarily on retrospective, self-reported user interviews, contextualized by seven months of researcher-led online community observation. Recruiting through Discord and LinkedIn (16 of 18 via LinkedIn) favored people connected to the community, and although our sample included non-owners and participants who paused involvement, it may underrepresent those who disengaged entirely. Furthermore, our evidence mainly captures people with existing software skills but no robotics experience; hence, pathways into robotics may differ for people without programming experience. Finally, we studied the ecosystem during its initial commercial rollout and active manufacturer support, an early phase marked by considerable enthusiasm, and the mechanisms of recursive participation may change as open-source platforms mature, transition to community governance, or lose company support.

\section{Conclusion}
Through seven months of online community observation and 18 interviews, we examined how consumers entered robotics and sustained their involvement in the Reachy Mini ecosystem. Company and community resources helped lower barriers to entry, while participants could in turn contribute applications, knowledge, and support that shaped opportunities for others. We describe this relationship as \textit{recursive participation} and outline five propositions that extend technology acceptance constructs to how participation and company stewardship create and maintain facilitating conditions.

\begin{acks}
We thank our participants for sharing their journeys into robotics with us, and the Reachy Mini community whose openness made this work possible.
\end{acks}

\balance
\bibliographystyle{ACM-Reference-Format}
\bibliography{references}

\end{document}